# Machine-Learning-Assisted Simulated Annealing for Two-Level Systems in Superconducting Qubits

*Yosep Park, Seong Yun Hong, and Yeonghun Lee**

Yosep Park
Department of Intelligent Semiconductor Engineering, Incheon National University, 119 Academy-ro, Yeonsu-gu, Incheon 22012, Republic of Korea

Seong Yun Hong
Department of Intelligent Semiconductor Engineering, Incheon National University, 119 Academy-ro, Yeonsu-gu, Incheon 22012, Republic of Korea

Yeonghun Lee*
Department of Electronics Engineering, Incheon National University, 119 Academy-ro, Yeonsu-gu, Incheon 22012, Republic of Korea

Department of Intelligent Semiconductor Engineering, Incheon National University, 119 Academy-ro, Yeonsu-gu, Incheon 22012, Republic of Korea

Research Institute for Engineering and Technology, Incheon National University, 119 Academy-ro, Yeonsu-gu, Incheon 22012, Republic of Korea

Email: y.lee@inu.ac.kr

Keyword: Two-level systems, Josephson Junctions, Machine-learning force field, Amorphous alumina

## Abstract

Two-level system (TLS) defects in superconducting qubits contribute to dielectric loss and charge noise, limiting qubit coherence times. Josephson junction tunnel barriers are considered major host regions for these defects, yet identifying their atomistic structures remains challenging due to the rare-event nature of structural transitions. To overcome this bottleneck, we present a machine-learning-assisted simulated annealing approach that integrates on-the-fly machine learning force field molecular dynamics (MLFF-MD) with quantum mechanical calculations. Through nanosecond-scale simulated annealing of amorphous alumina generated from scratch, we directly sample rare atomic fluctuations and identify an oxygen-centered bistable motif characterized by abrupt changes in the local Al–O bonding environment. Subsequent density functional theory (DFT)-nudged elastic band (NEB) calculations and numerical solutions of the one-dimensional (1D) Schrödinger equation along a mass-weighted configuration coordinate reveal inter-well quantum tunneling, yielding a sub-terahertz energy-level splitting. By extending atomistic simulations to nanosecond timescales while retaining *ab initio* accuracy, this simulated annealing methodology is uniquely suited for investigating atomistic TLS origins and guiding materials engineering in superconducting qubits.

## 1. Introduction

Superconducting qubits, particularly transmon qubits, represent a leading platform for scalable quantum computing.[1–4] Although technological advances have extended coherence times toward the millisecond regime, [3,4] further progress remains constrained by two-level systems (TLSs)—microscopic defects in which an atom or charge tunnels between two local configurations.[5–8] In particular, when TLS frequencies match the few-gigahertz operating frequencies of qubits, they induce resonant energy exchange, substantially reducing the energy relaxation time ($T_1$) and causing dielectric loss.[6,8–12]

Among various host regions, the Josephson junction (JJ) tunnel barrier—typically composed of amorphous alumina—is one of the primary sources of TLSs due to its disordered structure and exposure to strong electric fields.[13–16] Experimental studies indicate that nearly half of the observed TLSs originate within JJ barriers with proposed microscopic origins including dangling bonds, adsorbates, hindered OH rotors, and tunneling oxygen atoms.[17–19,42] In particular, Hung et al. [43] measured hundreds of TLSs in alumina and found typical dipole sizes of ~1 Å (often linked to lower-coordinated defects), alongside large-dipole defects unique to amorphous alumina attributed to oxygen-based TLSs. Among these candidates, oxygen-centered motifs are primary candidates because the smaller atomic mass of oxygen compared to aluminum yields a higher tunneling probability, making delocalized oxygen motion between local minima a prominent source for atomic-scale TLS candidates, although tightly coordinated oxygen motifs with smaller displacements may be atypical in structure.[20,21] Therefore, understanding the atomistic configurations responsible for TLS formation is necessary to guide material defect optimization and mitigate decoherence.[20–23]

However, identifying TLSs in JJ tunnel barriers remains highly challenging. TLS-related structural transitions in amorphous materials are rare in both space and time, with experimentally estimated densities on the order of $\sim 10^{21}$ $eV^{-1}$ $cm^{-3}$.[21] Because of their low density and rare occurrence, capturing TLS candidates in atomistic simulations requires extensive sampling of both configuration space and long timescales. From this perspective, molecular dynamics (MD) simulations can capture structural fluctuations and local rearrangements on femtosecond timescales.[21,24–25] Prior atomistic TLS searches have mainly used classical MD simulations of model glasses, combining inherent-structure sampling with NEB and 1D Schrödinger evaluations [44] or supervised machine-learning pair classifiers [45]. However, classical empirical pair potentials are unlikely to accurately describe the potential energy surfaces (PESs) of real device oxides. Also, resolving the subtle barriers and asymmetries governing few-GHz superconducting-qubit TLSs requires DFT accuracy. Conversely, conventional DFT and ab initio MD (AIMD) [26] exhibit $O(N^3)$ scaling that restricts simulations to small cells (<500 atoms) and picosecond timescales (<50 ps),[27,28] typically relying on known crystalline hosts [42] or externally generated amorphous structures [46]. To overcome these constraints, machine learning force fields (MLFFs) approximate DFT-level PESs at a fraction of the computational cost,[20,29] enabling self-consistent melt–quench glass generation and nanosecond-scale simulated annealing.[30]

In this work, as a proof-of-concept methodology demonstration tailored for superconducting qubits, we combine DFT-accuracy MLFF with nanosecond-scale melt–quench and simulated annealing of amorphous $Al_2O_3$. As in previous trajectory-based studies, the initial and final structures are obtained from MD snapshots and screened by static energy criteria, followed by DFT structural relaxations and NEB calculations to accurately resolve the local potential barrier. Subsequently, by solving the 1D Schrödinger equation along a mass-weighted configuration coordinate $Q$, we evaluated the energy-level splitting and corresponding wavefunction behavior. For superconducting quantum hardware, this approach provides a general atomistic foundation for identifying the microscopic origins of TLSs in quantum devices.

## 2. Computational Methods

DFT calculations were performed using the projector augmented-wave (PAW) [34] method as implemented in the Vienna ab initio simulation package (VASP). The exchange–correlation energy was treated using the Perdew–Burke–Ernzerhof (PBE) functional within the generalized gradient approximation (GGA).[35] Because the meV-scale energy asymmetries and barrier heights governing few-GHz TLSs in superconducting qubits can vary with the choice of exchange–correlation functional, careful consideration and additional evaluation using different functionals (e.g., PBEsol, meta-GGA, or hybrid functionals) will be valuable in future studies aimed at quantitative accuracy. A plane-wave energy cutoff of 400 eV was used. For structural relaxations of the amorphous models, a Γ-centered k-point mesh of $2 \times 2 \times 2$ was adopted. The self-consistent field (SCF) loop convergence criterion for structural relaxations was set to $10^{-6}$ eV, and atomic positions were relaxed until the force on each atom was less than 0.02 eV/Å.

To generate amorphous alumina structures and 1 ns MD trajectory efficiently, on-the-fly MLFFs based on Bayesian error estimation were trained using VASP. [29,36] The SCF convergence criterion during MLFF training was set to $10^{-4}$ eV with a $\Gamma$-centered **k**-point mesh of 1 x 1 x 1. The default radial and angular cutoff parameters were used to construct the MLFF descriptors. Amorphous structures were created through a sequential pre-melting, melting, and quenching protocol in a cubic cell matching the experimental density of 3.05 g / $\mathrm{cm}^3$. [39] The atoms were initially distributed randomly and subjected to a 2 ps pre-melting step at $T$ = 5000 K. The system was then subjected to a 10 ps melting step at $T$ = 2500 K. To form the amorphous configuration, the system was quenched from $T = 2500$ K to $T = 25$ K at a cooling rate of 100 K/ps.

Following structure generation, a 1 ns MD trajectory was generated in the *NVT* ensemble at 25 K using a Nosé–Hoover thermostat with a 2 fs time step. A temperature of 25 K was chosen to suppress large-scale thermal fluctuations while permitting long-time sampling of local structural events.[21] For NEB calculations, performed using VASP DFT, a spring constant of 5 $eV/Å^2$ was used. A Γ-centered k-point mesh of 2 × 2 × 2 was adopted. The SCF loop convergence criterion for structural relaxations was set to $10^{-6}$ eV, and atomic positions were relaxed until the maximum force component on each atom was less than 0.05 eV/Å.

## 3. Results and Discussion

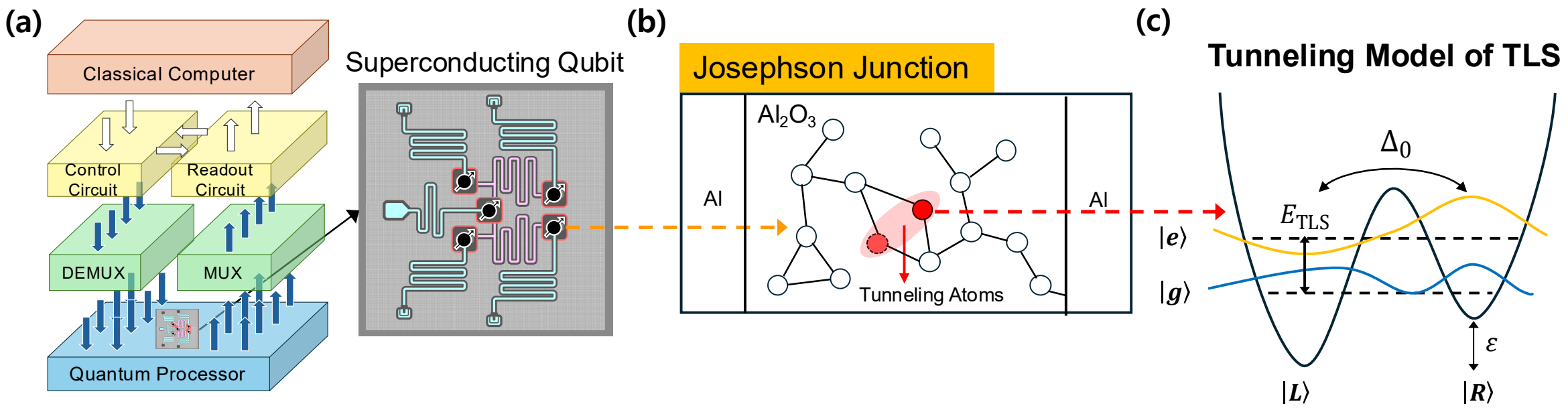

**Figure 1. Schematic of superconducting qubit architecture, defect environments, and TLS model.** (a) Schematic of the quantum computing system architecture and a superconducting qubit processor. (b) Structural model of atomic defect candidates within a Josephson junction tunnel barrier, including adsorbates, tunneling atoms, and dangling bonds. (c) Tunneling model of a two-level system (TLS), showing the position states ($|L\rangle$, $|R\rangle$), asymmetry energy ($\varepsilon$), tunneling splitting ($\Delta_0$), and energy eigenstates ($|g\rangle$, $|e\rangle$).

Figure 1(a) shows schematic of quantum computing architecture, combining with superconducting qubit. In superconducting qubits, JJs are important elements for operating qubits. Figure 1(b) shows a schematic structure model of JJs, comprising an Al-$Al_2O_3$-Al structure. In the JJ tunnel barrier region (i.e., amorphous alumina), there are TLSs associated with oxygen atom tunneling. Figure 1(c) schematically illustrates the tunneling model of a TLS embedded in a JJ tunnel barrier, where two localized configurations are separated by an energy barrier and characterized by the tunneling matrix element $\Delta_0$, asymmetry energy $\varepsilon$, and TLS splitting energy $E_{\mathrm{TLS}}$. To identify such two localized configurations of TLSs, it is crucial to analyze amorphous alumina containing these defects. For the efficient generation and precise modeling of this amorphous alumina, we employed a MLFF coupled with MD simulations, as illustrated in Figure 2.

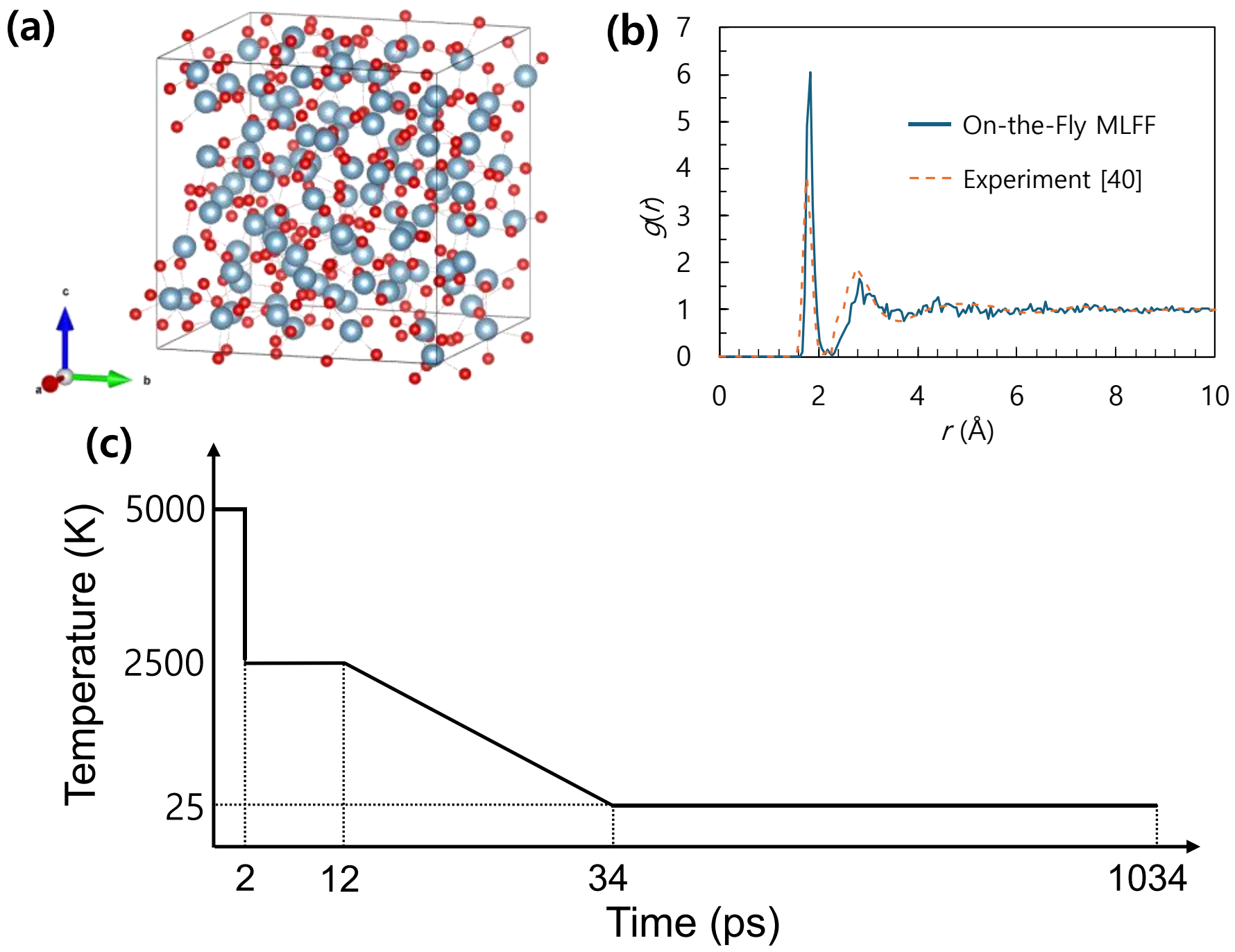

**Figure 2. Amorphous alumina model and the on-the-fly machine learning force field workflow.** (a) Structure of the 270-atom cubic amorphous alumina model. (b) Calculated radial distribution function (RDF) of the quenched amorphous alumina structure obtained from the on-the-fly MLFF simulation compared with reference data.[40] (c) Pre-melt, melt, and quench protocol followed by a 1 ns MD trajectory at 25 K.

To model the amorphous alumina tunnel barrier of a JJ, we employed an on-the-fly MLFF framework during MD simulations. The generated 270-atom cubic amorphous alumina model at the experimental density of 3.05 $g/cm^3$ (Figure 2(a)) reproduces the characteristic short-range order of amorphous alumina, as confirmed by the radial distribution function (RDF) of the representative quenched MLFF structure in Figure 2(b), which shows good overall agreement with the reference data [40] in both peak positions and structural features. The evaluated force errors, the Bayesian errors, and the force threshold monitored during the pre-melt, melt, and quench protocol are provided in Supporting Information S1. This agreement supports the suitability of the MLFF-generated amorphous alumina model for subsequent TLS candidate searches. Among various structural defects in amorphous alumina, local oxygen displacements represent a primary candidate motif for TLS formation. To search for oxygen-centered TLS candidates, we constructed an amorphous model and performed long-time thermal sampling using MLFF-MD (Figure 2(c)). Following structure generation, a 1 ns trajectory was collected at 25 K to identify TLS candidate environments characterized by fluctuations in local oxygen bonding configurations.[21] Details of the MD simulation parameters are provided in the computational methods section.

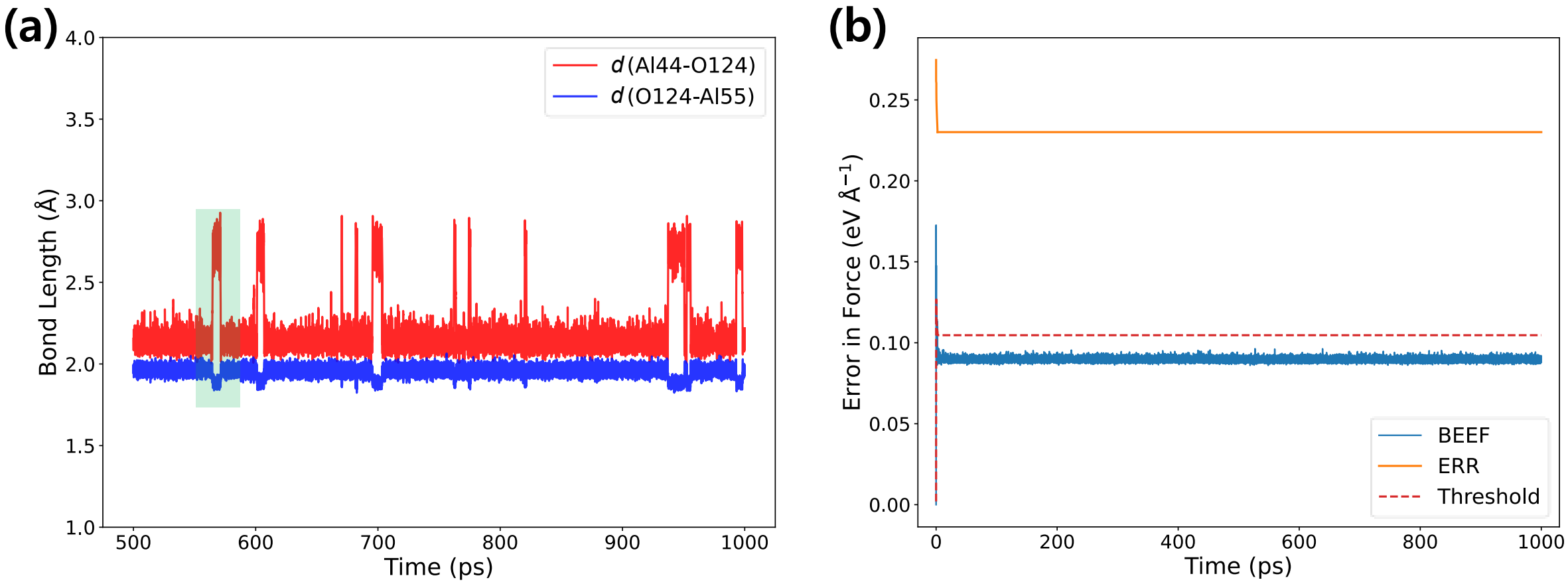

**Figure 3. Identification of a bistable candidate event and force-error tracking during the low-temperature MD trajectory.** (a) Time evolution of Al–O bond lengths $d$ around a target oxygen atom ($d$(Al44–O124) and $d$(O124–Al55), where the numbers after the element symbols denote the atomic indices in the 270-atom cell) during the 1 ns MLFF-MD trajectory at 25 K. The green box highlights an abrupt structural transition from which the initial (IS) and final (FS) configurations were extracted for PES analysis. (b) Force-error estimates as a function of time during the 1 ns MLFF-MD trajectory at 25 K, showing the Bayesian error estimation of

force (BEEF), the evolution of real error (ERR), and the predefined threshold for force error.[37,38]

To identify prospective atomistic environments of TLSs within amorphous alumina, we implemented a step-by-step workflow:

1. Long-time low-temperature MD sampling to observe abrupt bonding fluctuations.
2. Extraction of candidate initial state (IS) and final state (FS) snapshots from abrupt bonding changes, followed by DFT relaxation and IS–FS energy pre-screening.
3. DFT-NEB calculations to evaluate the minimum energy path and potential barrier.
4. 1D Schrödinger equation modeling along a mass-weighted configuration coordinate $Q$ to compute eigenstates and TLS splitting energy.

To search for oxygen-centered TLS candidates within the amorphous barrier, we performed a 1 ns MLFF-MD trajectory at 25 K. This low temperature was chosen to suppress large-scale structural rearrangements while permitting local atomic fluctuations that may reveal candidate bistable motifs.[21] Given the low experimental density of qubit-resonant TLSs ($\sim 10^{21}$ $eV^{-1}$ $cm^{-3}$, corresponding to $\sim 10^{-2}$ $GHz^{-1}$ $nm^{-3}$), our technique as implemented so far only produces a couple of verified TLS candidate structures—a present limitation of this proof-of-concept study—as observing few-GHz defects with statistical completeness requires sampling across many independent amorphous cells or larger volumes, which is rendered computationally feasible by reusing the trained MLFF.

We selected one trajectory segment showing an abrupt change in the local Al–O bonding environment and extracted snapshots immediately before and after the event.[44] As shown in Figure 3(a), an oxygen atom (O124) exhibits sudden changes in its neighboring Al–O bond lengths $d$(Al44–O124) and $d$(O124–Al55) (where the numbers after the element symbols denote the atomic indices in the 270-atom cell, and the green box in Figure 3(a) highlights one of the observed transitions for extracting an IS–FS pair), indicating localized structural rearrangements. Furthermore, such nanosecond-scale MD trajectories can be generated rapidly and in parallel with near-DFT accuracy by deploying the on-the-fly MLFF as a fixed trained potential or by employing pre-trained machine-learning interatomic potentials (MLIPs) such as SevenNet.[47] Throughout the 1 ns sampling trajectory, the force accuracy of the MLFF was continuously monitored (Figure 3(b)): the Bayesian and real force errors decreased during the initial stage of the simulation and subsequently remained stable below ~0.1 eV/Å and ~0.23 eV/Å, respectively, similar to values reported in prior on-the-fly MLFF studies,[37,38] supporting the reliability of the MLFF for the present structural sampling.

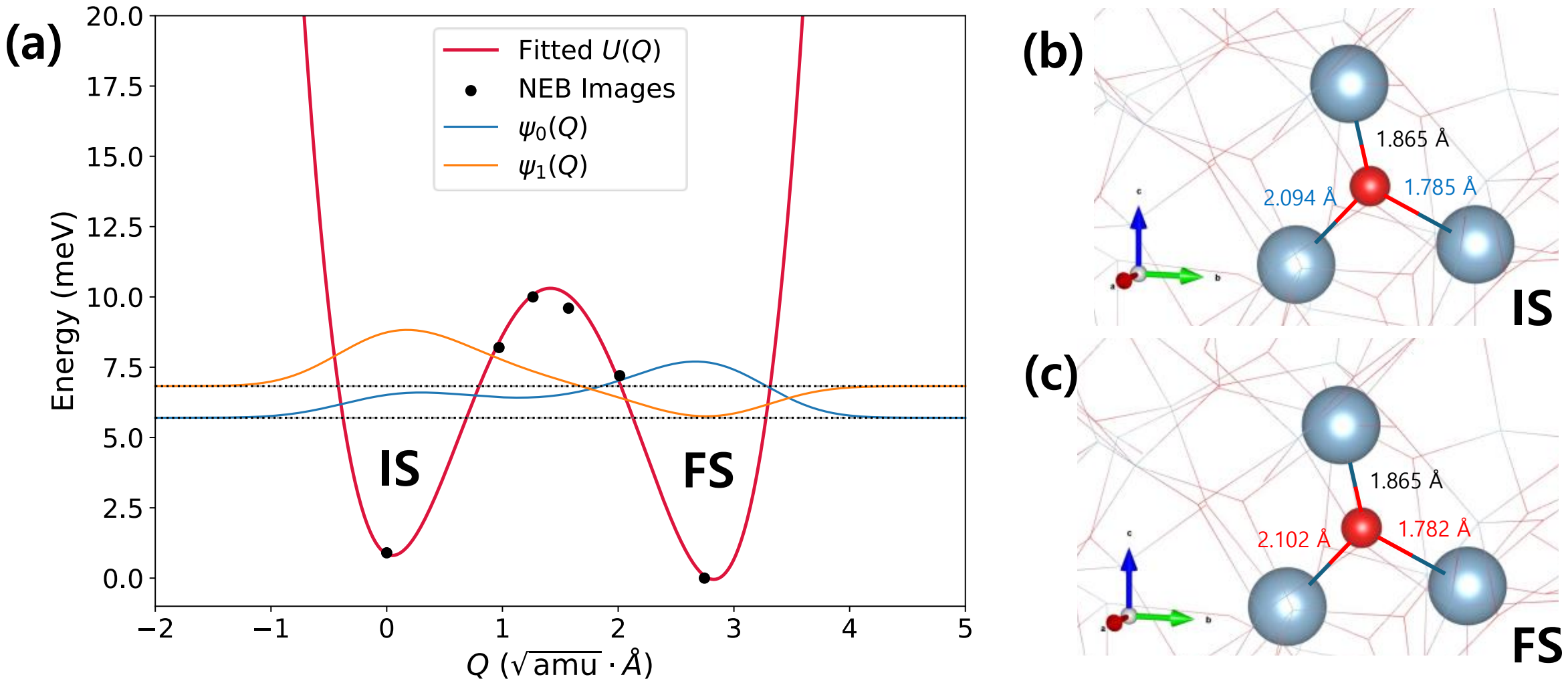

**Figure 4. Local atomic environment of the oxygen-induced TLS motif.** (a) Fitted potential energy $U(Q)$ along the mass-weighted configuration coordinate $Q$ (red curve) with NEB images (black dots) overlaid. The blue and orange curves represent the wavefunctions of the two lowest eigenstates $\psi_0(Q)$ and $\psi_1(Q)$ obtained by solving the 1D Schrödinger equation. Dotted lines indicate the energy eigenvalues $E_0$ and $E_1$, with the energy-level splitting defined as $E_{\text{TLS}} = E_1 - E_0$. The initial state (IS) and final state (FS) correspond to the two oxygen configurations separated by the double-well potential. (b–c) VESTA visualizations of the local atomic environment for the (b) IS (upper panel) and (c) FS (lower panel).

We selected one illustrative transition for DFT-NEB path evaluation by adopting an IS–FS energy pre-screening criterion to efficiently identify sub-terahertz TLS candidates.[45]

Specifically, snapshots before and after candidate transitions were first relaxed by DFT to evaluate the total energy difference $\Delta E = |E_{FS} - E_{IS}|$ between the initial and final states, and a threshold of $\Delta E < 1$ meV was used to select an optimal TLS candidate (with a DFT total energy difference of $\Delta E \approx 0.6$ meV). The relaxed IS and FS correspond to two distinct local minima associated with the displacement of a threefold-coordinated oxygen atom relative to its neighboring Al atoms (Figure 4(b) and 4(c)). Specifically, this oxygen-centered motif transitions between two minima with a subtle local Al–O bond-length change of ~0.01–0.015 Å (from 2.094 Å to 2.102 Å). Compared with experimental measurements of hundreds of TLSs in alumina by Hung et al. [43], which report typical dipole sizes of ~1 Å, this small displacement constrained by the local coordination suggests that the TLS reported here is likely atypical in structure. Although lower-coordinated TLSs (e.g., hindered OH rotors [42]) were not found in the present 270-atom bulk cell, our method does not assume a specific coordination number—since the trajectory analysis screens all atomic pairs—and can be applied to larger cells, interfaces, and hydrogenated models to identify lower-coordinated TLSs, while the mass-weighted coordinate $Q$ summed over all atoms also captures collective delocalized oxygen rearrangements.

To account for atomic masses in the subsequent quantum mechanical analysis, we mapped the minimum energy path obtained from NEB calculations onto a mass-weighted configuration coordinate $Q$.[31–33] This coordinate maps the multidimensional displacement between the initial and final structures onto a single effective one-dimensional coordinate. The mass-weighted coordinate increment ($\delta Q_j$) between two successive NEB images is defined as:

$$\delta Q_j = \sqrt{\sum_{i,\alpha} m_i \left(R_{i\alpha}^{j+1} - R_{i\alpha}^{j}\right)^2}, \tag{1}$$

where $i$ refers to the atom index, $\alpha \in \{x, y, z\}$ represents the Cartesian direction, $j$ is the index of the NEB image (from 0 to N-1, where N is the total number of images), $m_i$ is the mass of atom $i$, and $R_{i\alpha}^{j}$ is Cartesian coordinate of atom $i$ along direction $\alpha$ in the $j$-th NEB image. Here, $R_{i\alpha}^{j}$ and $R_{i\alpha}^{j+1}$ denote the Cartesian coordinates of atom $i$ in the $j$-th and $(j+1)$-th NEB images, respectively. The corresponding mass-weighted configuration coordinate $Q_j$ is then accumulated from these increments as:

$$Q_l = \sum_{j=0}^{l-1} \delta Q_j, \tag{2}$$

where $l$ is a summation index used to accumulate the mass-weighted path length. For the analysis presented in Figure 4, the initial configuration is set to $Q_0 = 0$. Along the mass-weighted coordinate $Q$, the potential energy $U(Q)$ was fitted using a fourth-order polynomial based on the NEB image energies:

$$U(Q) = c_4Q^4 + c_3Q^3 + c_2Q^2 + c_1Q + c_0, \tag{3}$$

where the fitting coefficients $(c_4, c_3, c_2, c_1, c_0)$ were determined from the NEB image energies. The $U(Q)$ was then incorporated into the 1D Schrödinger equation:

$$-\frac{\hbar^2}{2}\frac{d^2\psi(Q)}{dQ^2} + U(Q)\psi(Q) = E\psi(Q). \tag{4}$$

Solving Equation (4) yields the quantized energy eigenvalues and wavefunctions (Figure 4(a)). The probability weight of each wavefunction in the two wells provides a quantitative measure of the tunneling probability, while the difference between the two lowest energy eigenvalues yields the energy-level splitting $E_{\mathrm{TLS}}$ for this candidate motif. For the nearly symmetric double-well motif shown in Figure 4, solving the 1D Schrödinger equation along the mass-weighted configuration coordinate $Q$ [20,44,45] shows that $\psi_0$ and $\psi_1$ are distributed across the two distinct wells. The resulting eigenenergy splitting between the two lowest states is $E_{\mathrm{TLS}} = E_1 - E_0 \approx 271$ GHz (or 1.12 meV), demonstrating the capability of our atomistic methodology to capture inter-well tunneling states. The NEB calculations were performed by relaxing the atomic configurations along the reaction path, starting from linearly interpolated images between the initial and final states. The resulting minimum energy path was subsequently mapped onto the mass-weighted configuration coordinate $Q$. Therefore, the 1D representation does not itself affect the barrier height obtained from the multidimensional NEB calculations, although uncertainties associated with NEB convergence and alternative pathways remain.

The 1D configuration-coordinate approximation is widely employed in first-principles calculations of defect-related nonradiative recombination to describe electron–phonon coupling through an effective vibrational coordinate. [31–33] However, its application to TLS tunneling neglects transverse atomic motions and coupling between different degrees of freedom. Since the quantum tunneling path may differ from the classical minimum energy path, the resulting energy levels may deviate from those obtained using a multidimensional treatment. Quantitatively accurate $E_{\mathrm{TLS}}$ may therefore require higher-dimensional PESs and quantum mechanical calculations. Furthermore, as discussed in prior experimental and ab initio multi-well studies [42,43], external perturbations in operational Josephson junctions—such as local intrinsic strains [21] and electric fields [13,41]—can modulate the double-well potential profile and further influence the TLS splitting energy toward the gigahertz regime. Although the present methodology demonstration only identifies a couple of TLS candidate structures, evaluating atomic configurations with the trained MLFF is orders of magnitude faster than conventional DFT, enabling nanosecond simulated annealing and rapid MLFF-based winnowing steps to pre-screen promising initial and final (IS and FS) candidate structures prior to the DFT-NEB calculations required for evaluating GHz-regime TLSs in superconducting qubits. Moreover, additional high-precision DFT calculations (e.g., employing higher-level exchange–correlation functionals or denser NEB sampling) may be required in future studies to further refine the meV-scale barrier profiles and GHz-level tunneling splittings.

## 4. Conclusion

In this study, we established a machine-learning-assisted nanosecond simulated annealing and atomistic evaluation methodology to identify and evaluate TLS candidates in amorphous alumina. To demonstrate this methodology, the approach was applied to a nanosecond MLFF-MD trajectory, isolating an oxygen-centered bistable motif via DFT structural relaxation and IS–FS energy pre-screening. Subsequent DFT-NEB and 1D Schrödinger equation calculations along the mass-weighted coordinate $Q$ yielded its potential energy profile, quantum eigenstates, and energy-level splitting. Because the present technique so far only produces a couple of TLS structures, future studies can integrate our trained MLFF (or universal MLIPs [46] such as SevenNet [47]) with Monte Carlo sampling and winnowing steps [44] to efficiently obtain candidate initial and final structures prior to nanosecond annealing and construct representative energy distributions of TLS candidates. In summary, this integrated methodology offers a systematic framework for identifying and evaluating atomistic TLS candidate environments not only in Josephson junction tunnel barriers but also across amorphous oxide interfaces, oxidized qubit surfaces, and other low-loss dielectric substrates.

## Acknowledgements

This work was supported by K-CHIPS(Korea Collaborative & High-tech Initiative for Prospective Semiconductor Research) (2410012153, RS-2025-02310666, 25073-15FC) funded by the Ministry of Trade, Industry & Energy (MOTIE, Korea).

## Data Availability Statement

The data that support the findings of this study are available from the corresponding author upon reasonable request.

## References

[1] A. P. M. Place, L. V. H. Rodgers, P. Mundada, B. M. Smitham, M. Fitzpatrick, Z. Leng, A. Premkumar, J. Bryon, A. Vrajitoarea, S. Sussman, G. Cheng, T. Madhavan, H. K. Babla, X. H. Le, Y. Gang, B. Jäck, A. Gyenis, N. Yao, R. J. Cava, N. P. de Leon, A. A. Houck,

“New material platform for superconducting transmon qubits with coherence times exceeding 0.3 milliseconds”, Nat. Commun. 2021, 12, 1779.

[2] J. M. Gambetta, J. M. Chow, M. Steffen, “Building logical qubits in a superconducting quantum computing system”, npj Quantum Inf. 2017, 3, 2.

[3] M. P. Bland, F. Bahrami, J. G. C. Martinez, P. H. Prestegaard, B. M. Smitham, A. Joshi, E. Hedrick, S. Kumar, A. Yang, A. C. Pakpour-Tabrizi, A. Jindal, R. D. Chang, G. Cheng, N. Yao, R. J. Cava, N. P. de Leon, A. A. Houck, “Millisecond lifetimes and coherence times in 2D transmon qubits”, Nature 2025, 647, 343.

[4] M. Tuokkola, Y. Sunada, H. Kivijärvi, J. Albanese, L. Grönberg, J.-P. Kaikkonen, V. Vesterinen, J. Govenius, M. Möttönen, “Methods to achieve near-millisecond energy relaxation and dephasing times for a superconducting transmon qubit”, Nat. Commun. 2025, 16, 5421.

[5] H. Deng, Z. Song, R. Gao, T. Xia, F. Bao, X. Jiang, H.-S. Ku, Z. Li, X. Ma, J. Qin, H. Sun, C. Tang, T. Wang, F. Wu, W. Yu, G. Zhang, X. Zhang, J. Zhou, X. Zhu, Y. Shi, H.-H. Zhao, C. Deng, “Titanium Nitride Film on Sapphire Substrate with Low Dielectric Loss for Superconducting Qubits”, Phys. Rev. Appl. 2023, 19, 024013.

[6] J. M. Martinis, K. B. Cooper, R. McDermott, M. Steffen, M. Ansmann, K. D. Osborn, K. Cicak, S. Oh, D. P. Pappas, R. W. Simmonds, C. C. Yu, “Decoherence in Josephson Qubits from Dielectric Loss”, Phys. Rev. Lett. 2005, 95, 210503.

[7] Y. Shalibo, Y. Rofe, D. Shwa, F. Zeides, M. Neeley, J. M. Martinis, N. Katz, “Lifetime and Coherence of Two-Level Defects in a Josephson Junction”, Phys. Rev. Lett. 2010, 105, 177001.

[8] R. Barends, J. Kelly, A. Megrant, D. Sank, E. Jeffrey, Y. Chen, Y. Yin, B. Chiaro, J. Mutus, C. Neill, P. O’Malley, P. Roushan, J. Wenner, T. C. White, A. N. Cleland, J. M. Martinis, “Coherent Josephson Qubit Suitable for Scalable Quantum Integrated Circuits”, Phys. Rev. Lett. 2013, 111, 080502.

[9] K. B. Cooper, M. Steffen, R. McDermott, R. W. Simmonds, S. Oh, D. A. Hite, D. P. Pappas, J. M. Martinis, “Observation of Quantum Oscillations between a Josephson Phase Qubit and a Microscopic Resonator Using Fast Readout”, Phys. Rev. Lett. 2004, 93, 180401.

[10] C. Müller, J. H. Cole, J. Lisenfeld, “Towards understanding two-level-systems in amorphous solids: insights from quantum circuits”, Rep. Prog. Phys. 2019, 82, 124501.

[11] M. Constantin, C. C. Yu, J. M. Martinis, “Saturation of two-level systems and charge noise in Josephson junction qubits”, Phys. Rev. B 2009, 79, 094520.

[12] M. Constantin, C. C. Yu, “Microscopic Model of Critical Current Noise in Josephson Junctions”, Phys. Rev. Lett. 2007, 99, 207001.

[13] A. Bilmes, S. Volosheniuk, A. V. Ustinov, J. Lisenfeld, “Probing defect densities at the edges and inside Josephson junctions of superconducting qubits”, npj Quantum Inf. 2022, 8, 24.

[14] T. C. DuBois, S. P. Russo, J. H. Cole, “Atomic delocalization as a microscopic origin of two-level defects in Josephson junctions”, New J. Phys. 2015, 17, 023017.

[15] T. C. DuBois, M. C. Per, S. P. Russo, J. H. Cole, “Delocalized Oxygen as the Origin of Two-Level Defects in Josephson Junctions”, Phys. Rev. Lett. 2013, 110, 077002.

[16] L. Zeng, D. T. Tran, C.-W. Tai, G. Svensson, E. Olsson, “Atomic structure and oxygen deficiency of the ultrathin aluminium oxide barrier in $Al/AlO_x/Al$ Josephson junctions”, Sci. Rep. 2016, 6, 29679.

[17] J. Lisenfeld, A. Bilmes, A. Megrant, R. Barends, J. Kelly, P. Klimov, G. Weiss, J. M. Martinis, A. V. Ustinov, “Electric field spectroscopy of material defects in transmon qubits”, npj Quantum Inf. 2019, 5, 105.

[18] A. Bilmes, A. Megrant, P. Klimov, G. Weiss, J. M. Martinis, A. V. Ustinov, J. Lisenfeld, “Resolving the positions of defects in superconducting quantum bits”, Sci. Rep. 2020, 10, 3090.

[19] A. Bilmes, S. Volosheniuk, J. D. Brehm, A. V. Ustinov, J. Lisenfeld, “Quantum sensors for microscopic tunneling systems”, npj Quantum Inf. 2021, 7, 27.

[20] Z. Wang, C. C. Yu, R. Wu, “Why superconducting Ta qubits have fewer tunneling two-level systems at the vacuum-oxide interface than Nb qubits”, Phys. Rev. Appl. 2025, 23, 024017.

[21] A. P. Paz, I. V. Lebedeva, I. V. Tokatly, A. Rubio, “Identification of structural motifs as tunneling two-level systems in amorphous alumina at low temperatures”, Phys. Rev. B 2014, 90, 224202.

[22] G. J. Grabovskij, T. Peichl, J. Lisenfeld, G. Weiss, A. V. Ustinov, “Strain Tuning of Individual Atomic Tunneling Systems Detected by a Superconducting Qubit”, Science 2012, 338, 232.

[23] J. Lisenfeld, G. J. Grabovskij, C. Müller, J. H. Cole, G. Weiss, A. V. Ustinov, “Observation of directly interacting coherent two-level systems in an amorphous material”, Nat. Commun. 2015, 6, 6182.

[24] T. Damart, D. Rodney, “Atomistic study of two-level systems in amorphous silica”, Phys. Rev. B 2018, 97, 014201.

[25] Y. Shi, W. Wang, Q. Zhou, Q. Xia, D. Hua, Z. Huang, L. Chai, H. Wang, P. Wang, “A Molecular Dynamics Study on the Defect Formation and Mechanical Behavior of Molybdenum Disulfide under Irradiation”, ACS Appl. Mater. Interfaces 2024, 16, 29453.

[26] M. E. Tuckerman, P. J. Ungar, T. von Rosenvinge, M. L. Klein, “Ab Initio Molecular Dynamics Simulations”, *J. Phys. Chem.* **1996**, *100*, 12878.

[27] Y.-L. Niu, X. Chen, T.-C. Zhang, Y.-C. Gao, Y.-P. Chen, N. Yao, Z.-H. Fu, Q. Zhang, “A large-scale on-the-fly machine learning molecular dynamics simulation to explore lithium metal battery interfaces”, J. Energy Chem. 2025, 110, 356.

[28] P. Mo, Y. Zhang, Z. Zhao, H. Sun, J. Li, D. Guan, X. Ding, X. Zhang, B. Chen, M. Shi, D. Zhang, D. Lu, Y. Wang, J. Huang, F. Liu, X. Li, M. Chen, J. Cheng, B. Liang, W. E, J. Dai, L. Zhang, H. Wang, J. Liu, “High-speed and low-power molecular dynamics processing unit (MDPU) with ab initio accuracy”, npj Comput. Mater. 2024, 10, 253.

[29] R. Jinnouchi, F. Karsai, G. Kresse, “On-the-fly machine learning force field generation: Application to melting points”, Phys. Rev. B 2019, 100, 014105.

[30] C. Faller, M. Kaltak, G. Kresse, “Density-based long-range electrostatic descriptors for machine learning force fields”, J. Chem. Phys. 2024, 161, 214701.

[31] A. Alkauskas, Q. Yan, C. G. Van de Walle, “First-principles theory of nonradiative carrier capture via multiphonon emission”, Phys. Rev. B 2014, 90, 075202.

[32] S. Y. Hong, L. Z. Tan, K. H. Lee, Y. Kang, Y. Lee, “Radiative Electronic Bound States in the Continuum from Defects in Semiconductors”, *Nano Lett.* **2026**, *26*, 7605.

[33] Y. Lee, Y. Hu, X. Lang, D. Kim, K. Li, Y. Ping, K. C. Fu, K. Cho, “Spin-defect qubits in two-dimensional transition metal dichalcogenides operating at telecom wavelengths”, *Nat. Commun.* **2022**, *13*, 7501.

[34] P. E. Blöchl, “Projector augmented-wave method”, Phys. Rev. B 1994, 50, 17953.

[35] J. P. Perdew, K. Burke, M. Ernzerhof, “Generalized Gradient Approximation Made Simple”, Phys. Rev. Lett. 1996, 77, 3865.

[36] C. Verdi, F. Karsai, P. Liu, R. Jinnouchi, G. Kresse, “Thermal transport and phase transitions of zirconia by on-the-fly machine-learned interatomic potentials”, npj Comput. Mater. 2021, 7, 156.

[37] Zhang, G.; Liu, W.; Hu, T.; Shuai, S.; Chen, C.; Xu, S.; Ren, W.; Wang, J.; Ren, Z. “On-the-fly machine learning force field study of liquid-Al/$\alpha$-$Al_2O_3$ interface”, *Applied Surface Science* 2023, *638*, 158141.

[38] S. Ganisetti, T. Du, N. M. A. Krishnan, M. M. Smedskjaer, “On-the-fly machine learning force fields for alkali silicate glasses”, *Phys. Rev. Mater.* **2025**, *9*, 115601.

[39] H. Momida, T. Hamada, Y. Takagi, T. Yamamoto, T. Uda, T. Ohno, “Theoretical study on dielectric response of amorphous alumina”, Phys. Rev. B 2006, 73, 054108.

[40] G. Gutiérrez, B. Johansson, “Molecular dynamics study of structural properties of amorphous $Al_2O_3$”, *Phys. Rev. B* **2002**, *65*, 104202.

[41] J. Lisenfeld, A. Bilmes, A. V. Ustinov, “Enhancing the coherence of superconducting quantum bits with electric fields”, npj Quantum Inf. 2023, 9, 8.

[42] A. Holder, K. D. Osborn, C. J. Lobb, C. B. Musgrave, “Bulk and Surface Tunneling Hydrogen Defects in Alumina”, Phys. Rev. Lett. 2013, 111, 065901.

[43] C. C. Hung, L. Yu, N. Foroozani, S. Fritz, D. Gerthsen, K. D. Osborn, “Probing Hundreds of Individual Quantum Defects in Polycrystalline and Amorphous Alumina”, Phys. Rev. Appl. 2022, 17, 034025.

[44] D. Khomenko, C. Scalliet, L. Berthier, D. R. Reichman, F. Zamponi, “Depletion of Two-Level Systems in Ultrastable Computer-Generated Glasses”, Phys. Rev. Lett. 2020, 124, 225901.

[45] S. Ciarella, D. Khomenko, L. Berthier, F. C. Mocanu, D. R. Reichman, C. Scalliet, F. Zamponi, “Finding defects in glasses through machine learning”, Nat. Commun. 2023, 14, 4229.

[46] C. Méndez et al., “From Atomistic Impurity Landscapes to Two-Level-System Distributions and Microwave Loss: Hydrogen-Induced Losses in $Nb_2O_{5-\delta}$ and $Ta_2O_{5-\delta}$”, arXiv:2603.17194 2026.

[47] Y. Park, J. Kim, S. Hwang, S. Han, “Scalable Parallel Algorithm for Graph Neural Network Interatomic Potentials in Molecular Dynamics Simulations”, J. Chem. Theory Comput. 2024, 20, 4857.

Supporting Information

# Machine-Learning-Assisted Simulated Annealing for Two-Level Systems in Superconducting Qubits

Yosep Park, Seong Yun Hong, and Yeonghun Lee*

## Supporting Information S1. On-the-fly training process of machine learning force field for amorphous alumina

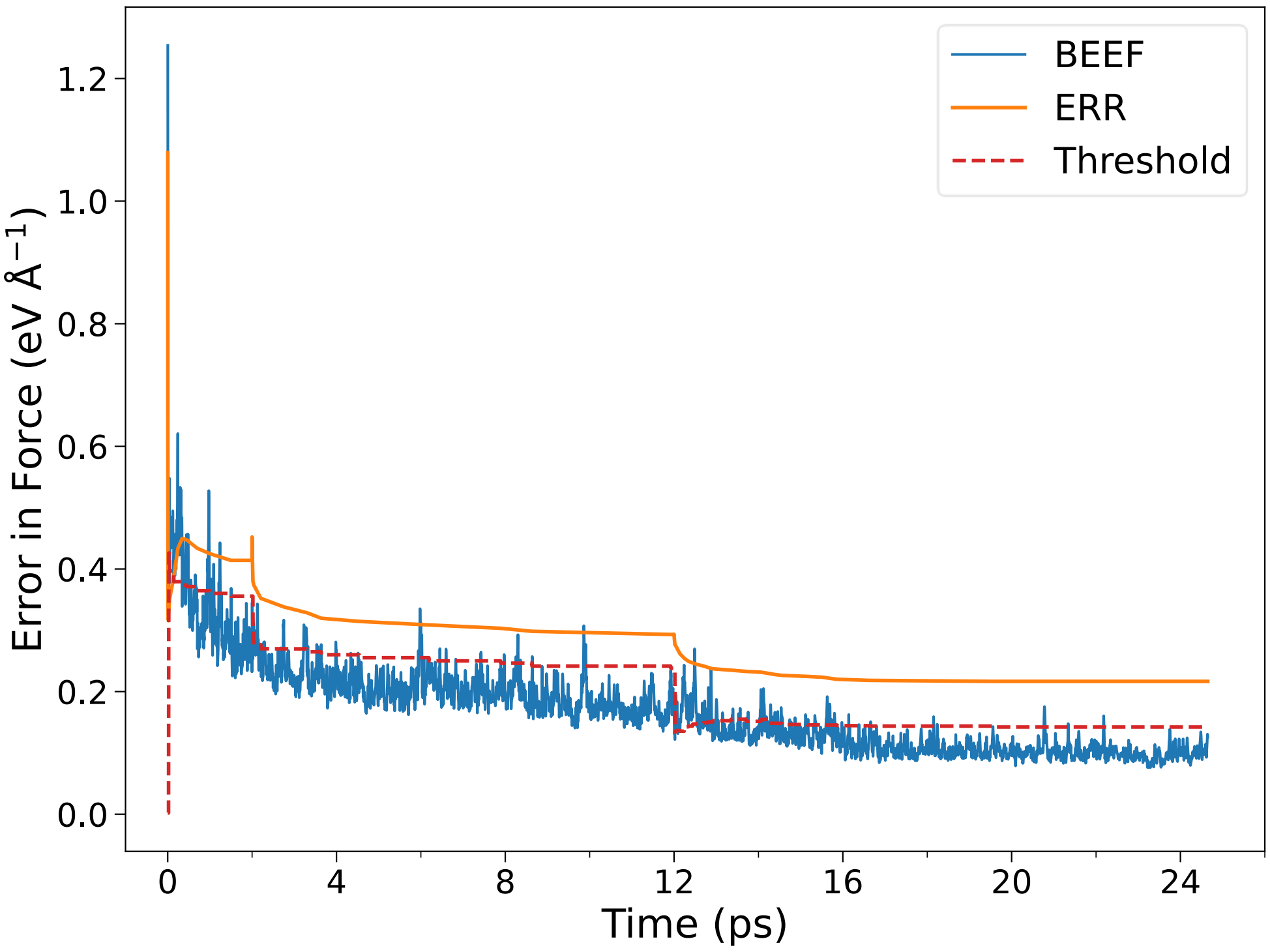

**Figure S1. Force error evolution during the construction of amorphous alumina.** The plot shows the force error as a function of time during the pre-melt, melt, and quench simulations. The blue line represents the Bayesian error estimation of force (BEEF), the orange line indicates the evolution of real error (ERR), and the dashed red line marks the predefined threshold for force error.